\ifdefined\pdfoutput\pdfoutput=1\fi
\documentclass[a4paper,11pt]{article}
\usepackage[T1]{fontenc}
\usepackage{lmodern}
\usepackage[left=20mm,right=20mm,top=20mm,bottom=22mm]{geometry}
\usepackage{amsmath,amssymb,amsthm,mathtools}
\usepackage{enumitem,booktabs,array,float}
\usepackage{xcolor}
\definecolor{diffgray}{gray}{0.90}

\usepackage{algorithm}
\usepackage{listings}
\usepackage[hidelinks]{hyperref}
\setlist{itemsep=2pt,topsep=4pt}
\theoremstyle{definition}
\newtheorem{theorem}{Theorem}
\newtheorem{lemma}[theorem]{Lemma}
\newtheorem{corollary}[theorem]{Corollary}

\DeclareMathOperator{\dist}{dist}
\DeclareMathOperator{\hop}{hop}

\newcommand{\settled}{\texttt{settled}}
\newcommand{\ptr}{\texttt{ptr}}
\newcommand{\topop}{\texttt{top()}}
\newcommand{\vtx}{\texttt{vertex}}
\floatname{algorithm}{Algorithm}
\title{Pruned Report-and-Run: An Optimal APSP Algorithm under the Path-Comparison Model\thanks{This paper supersedes the earlier preprint~\cite{rr} (\texttt{arXiv:2612.03886}).}}
\author{%
	Ken-ichi Kawarabayashi\thanks{National Institute of Informatics \& The University of Tokyo, Tokyo, Japan, \texttt{k\_keniti@nii.ac.jp}. Supported by the Alexander von Humboldt Foundation (Humboldt Research Award), JSPS Kakenhi 26K21777 and JP25K24465, and by JST ASPIRE JPMJAP2302.}
	\and
	Yu Kohara\thanks{The University of Tokyo, Tokyo, Japan, \texttt{koharayu@is.s.u-tokyo.ac.jp}.}
	\and
	Takuma Masuda\thanks{The University of Tokyo, Tokyo, Japan, \texttt{masuda-takuma@is.s.u-tokyo.ac.jp}.}
}
\date{December 5, 2026}
\begin{document}
\raggedbottom
\maketitle

\begin{abstract}
We present the \emph{Pruned Report-and-Run algorithm} (PR\&R algorithm), a deterministic algorithm in the path-comparison model that, given an $n$-vertex, $m$-edge directed graph with arbitrary real edge weights, solves the All-Pairs Shortest Paths (APSP) problem in $O(n(n + m))$ time, or detects a negative-weight cycle if one exists. This algorithm matches the theoretical lower bounds for APSP in the path-comparison model across all graph densities, closing a gap between upper and lower bounds that has remained open for over three decades since Karger, Koller, and Phillips (1993). We first introduce the \emph{Report-and-Run algorithm} (R\&R algorithm), which alternates between sharing shortest-path information across adjacent vertices (Report) and settling at most one vertex from each source and relaxing its outgoing edges (Run). As our key improvement over R\&R, we prune the Report phase using the first and last edges of selected shortest paths, bounding the number of path-length comparisons by $O(nm)$ and the total running time by $O(n(n + m))$. We also discuss variants including finding the $k$ nearest vertices and practical heuristics.
\end{abstract}
\clearpage

\section{Introduction}

Let $G = (V, E, w)$ be a directed graph with $n = |V|$ vertices, $m = |E|$ edges, and an edge-weight function $w : E \to \mathbb{R}$. If $G$ has no negative-weight cycle, the All-Pairs Shortest Paths (APSP) problem asks for a shortest path for every ordered pair $(s, t) \in V^2$ (outputting the distance matrix or the predecessor matrix depending on the model of computation, with $\infty$ or undefined entries for unreachable pairs); otherwise, the algorithm must detect a negative-weight cycle.

We first introduce the \emph{Report-and-Run algorithm} (R\&R algorithm) for directed graphs with non-negative edge weights. Much like Dijkstra's algorithm, the R\&R algorithm settles vertices from each source in nondecreasing order of distance, but avoids priority queues by identifying the next vertex to settle through notifications (``Reports'') from adjacent sources and stack-based candidate management. On directed graphs of constant maximum in-degree and out-degree, the total cost of Reports can be amortized against edge relaxations, yielding a deterministic $O(n^2)$-time algorithm for APSP.

The constant-degree assumption in the R\&R algorithm is needed because whenever the top of the stack for a source $u$ is updated, $u$ scans all of its incoming edges to send notifications. We eliminate the constant-degree assumption by recording the first and last edges of each selected shortest path and sending notifications only to the vertices that need them. The \emph{Pruned Report-and-Run algorithm} (PR\&R algorithm) is this pruned improvement of R\&R.

\begin{theorem}\label{thm:main}
In the path-comparison model, there is a deterministic $O(n(n + m))$-time, $O(n^2 + m)$-space algorithm that, given a real-weighted directed graph, either detects a negative-weight cycle or solves APSP (outputting a predecessor matrix). In particular, the algorithm performs $O(nm)$ path-length comparisons.
\end{theorem}

Karger, Koller, and Phillips~\cite[Corollary~3.5]{kkp} proved that in the path-comparison model~\cite[Definition~6]{kkp}, solving APSP on simple directed graphs with $m = \Omega(n)$ requires $\Omega(nm)$ path-length comparisons in the worst case. Thus, PR\&R matches this lower bound for simple directed graphs. When $m = o(n)$, it also matches the $\Omega(n^2)$ output-size lower bound and is therefore optimal for every graph density.

\subsection{Related Work}
Classically, the Floyd--Warshall algorithm~\cite{floyd1962,warshall1962} solves APSP in $O(n^3)$ time. For non-negative real weights, running Dijkstra's algorithm~\cite{dijkstra} with Fibonacci heaps~\cite{fibonacci} from every vertex takes $O(mn + n^2 \log n)$ time, which Pettie~\cite{pettie2004} improved to $O(mn + n^2 \log \log n)$ in the comparison--addition model, which PR\&R improves when $m = o(n \log \log n)$. In terms of comparison--addition complexity (counting only comparisons and additions, rather than total running time), Pettie~\cite{pettie2002} showed an $O(mn \log \alpha(m, n))$ upper bound for general directed graphs.\footnote{$\alpha$ denotes the inverse Ackermann function.}

In other models, Orlin and V\'egh~\cite{orlin-vegh} achieved $O(nm)$ time for non-negative integer weights in the word-RAM model. For undirected graphs, Pettie and Ramachandran~\cite{pettie-ramachandran2005} gave an $O(mn \log \alpha(m, n))$-time algorithm, which this paper also improves on sparse undirected graphs. For dense graphs, Alman and Vassilevska Williams~\cite{alman-williams2026} recently refuted the APSP hypothesis (no $O(n^{3 - \varepsilon})$-time algorithm for fixed $\varepsilon > 0$ on polynomially bounded integer weights, or real weights via known reductions) with a deterministic $O(n^{2.9995})$-time algorithm.

Alongside the $\Omega(nm)$ lower bound mentioned above, Karger, Koller, and Phillips~\cite{kkp} proposed the Hidden Paths algorithm, which simultaneously explores shortest paths from all sources and shares information across them in $O(m^* n + n^2 \log n)$ time, where $m^*$ is the number of edges belonging to shortest paths. Building on this idea, Brodnik and Grgurovi\v{c}~\cite{brodnik-grgurovic} maintained sorted settled lists and edge pointers round by round, but used auxiliary single-source shortest path computations to resolve dependencies and thus did not achieve $O(n^2)$ time on sparse graphs. Although sharing information across multiple sources is similar in spirit to R\&R and PR\&R, a gap between the known upper bounds and the $\Omega(nm)$ lower bound has remained open for over three decades in the path-comparison model when $m = \Omega(n)$ and $m = o(n \log n)$. In this paper, we close this longstanding gap by giving a matching upper bound.

\subsection{Models of Computation}
We primarily work in the path-comparison model~\cite[Definition~6]{kkp}. In this model, edge weights may be accessed only through an oracle that takes two paths $\pi_1, \pi_2$ in the graph (allowing walks with cycles as well as empty paths) and compares their weights in $O(1)$ time.\footnote{Path concatenation is supported in $O(1)$ time, e.g., via pointer representations.} Standard unit-cost operations are permitted on vertex identifiers, hop counts, array indices, and memory accesses, and running-time bounds count all elementary operations, not only path-length comparisons. Our algorithm does not use word-level bitwise operations as in the word-RAM model.

In the path-comparison model, the output is a predecessor matrix $P$ where $P[s, t]$ is the predecessor of $t$ on the selected shortest $s$--$t$ path for each reachable pair $(s, t)$ with $s \ne t$, while diagonal entries $P[s, s]$ (empty paths) and unreachable entries are undefined. For parallel edges between the same ordered pair of vertices, keeping one minimum-weight edge with fixed tie-breaking rules and recording its original edge ID takes $O(n^2 + m)$ time, $O(n^2)$ space, and at most $m$ edge-weight comparisons via direct indexing; if parallel edges were present, we also return the recorded original edge ID for each defined entry $P[s, t]$. Under non-negative weights, self-loops can also be removed. Hence we assume without loss of generality that the graph is simple (keeping self-loops only until after negative-cycle detection in Section~\ref{sec:negative}).

In the comparison--addition model used in Corollary~\ref{cor:negative} and Sections~\ref{sec:discussion}--\ref{sec:prr-operation-counts} (unless otherwise noted), edge weights are treated as exact real numbers manipulated only by comparison and addition, each in $O(1)$ time; all other aspects of the computational model and time accounting remain the same. Note that the $\Omega(nm)$ lower bound of~\cite{kkp} applies to the path-comparison model and is not a lower bound in the comparison--addition model.

\section{Preliminaries and Overview}\label{sec:overview}

Except in Section~\ref{sec:negative}, we assume that the input directed graph has non-negative edge weights. For simplicity, Sections~\ref{sec:overview}--\ref{sec:prr} describe the algorithm using distance pairs $D[s, v]$ (defined below); its implementation in the path-comparison model and handling of negative weights are verified in Section~\ref{sec:complexity}.

\paragraph{Notation.}
Assign the vertices distinct identifiers $0, \ldots, n - 1$, used as array indices and to break ties. All arrays and lists are $0$-indexed. For each source $s$ and vertex $v$ reachable from $s$, let $\dist(s, v)$ be the shortest-path distance from $s$ to $v$, and let $\hop(s, v)$ be the minimum number of edges among shortest $s$--$v$ paths. Define
\[
	\delta(s, v) = (\dist(s, v), \hop(s, v)), \qquad
	\kappa(s, v) = (\delta(s, v), v).
\]
Distance pairs $\delta$ and keys $\kappa$ are compared lexicographically. Unless stated otherwise, a \emph{shortest path} $\pi(s, v)$ refers to the unique path that is lexicographically minimum in weight, hop count, and reversed vertex sequence from $v$ to $s$; in particular, it achieves both $\dist(s, v)$ and $\hop(s, v)$. Addition of distance pairs is componentwise: $(d, \ell) + (d', \ell') \coloneq (d + d', \ell + \ell')$. Traversing an edge $e = (x, t)$ adds $(w(e), 1)$; thus, appending any edge (including a zero-weight edge) strictly increases the distance pair lexicographically.

For unreachable $v$, we set $\dist(s, v) = \delta(s, v) = \kappa(s, v) = \infty$, where $\infty$ exceeds every finite distance pair, key, or vertex identifier, with $(\infty, v) = \infty$ and $\infty + (w, 1) = \infty$.\footnote{When the distance coordinate of $\infty$ is needed, we treat it as $\infty$.}

\subsection{Overview of R\&R}\label{sec:overview-rr}

In standard Dijkstra's algorithm, each source maintains a priority queue to choose the next vertex to settle. In APSP, however, all sources can be processed in rounds and share settled-vertex information across vertices. The R\&R algorithm maintains, for each source $s$, a sorted list $L[s]$ of settled vertices (whose vertex set we denote by $S_s$) and a stack $H[s]$ of candidate keys. Initially, each $s \in V$ settles itself with $D[s, s] = (0, 0)$ and relaxes its outgoing edges; the algorithm then repeats the following Report and Run phases $n - 1$ times:
\begin{enumerate}
	\item \textbf{Report:} For each edge $e = (s, u) \in E$, find the first vertex in $L[u] \setminus S_s$ and report it to $s$; if none exists and $H[u]$ is nonempty, report $H[u].\topop.\vtx$ (Initial Report). Whenever a notification improves $H[u].\topop$, re-report the updated top vertex to $s$ along every incoming edge $(s, u)$ of $u$; Report ends once no stack top improves (Additional Report).
	\item \textbf{Run:} For each $s \in V$ with nonempty $H[s]$, settle $H[s].\topop.\vtx$, remove it from $H[s]$, and relax all of its outgoing edges.
\end{enumerate}

Correctness of this algorithm holds regardless of vertex degrees (Section~\ref{sec:rr}). Moreover, on directed graphs of constant maximum in-degree and out-degree, the total cost of Reports can be amortized against edge relaxations, so the algorithm runs in deterministic $O(n^2)$ time (Appendix~\ref{app:rr-complexity}).

\subsection{Overview of PR\&R}\label{sec:intuition}

In the R\&R algorithm, whenever $H[u].\topop$ improves (with top vertex $t$), $u$ reports $t$ along every incoming edge $(s, u) \in E$. However, does $u$ really need to notify all such sources $s$?

Suppose $t$ is the next vertex to settle from $s$, i.e., $t$ minimizes $\kappa(s, \cdot)$ among unsettled vertices. Assume that the shortest path from $s$ to $t$ has at least two edges,\footnote{This includes the case $u = x$, i.e., $\pi(s, t) = s \to u \to t$. Single-edge paths ($s \to t$) are reported directly during Initial Report.}
\[
	\pi(s, t) = s \to u \leadsto x \to t.
\]

Under the tie-breaking rule defined above, every subpath of $\pi(s, t)$ is also the unique shortest path (so $\pi(u, t)$ and $\pi(s, x)$ are subpaths of $\pi(s, t)$).\footnote{If a subpath were not minimal under the same tie-breaking rule, replacing it in $\pi(s, t)$ with a smaller path would yield a contradiction.} In particular:
\begin{enumerate}
	\item The shortest path $\pi(u, t)$ is a suffix of $\pi(s, t)$ and shares its last edge $(x, t)$; thus $x$ can be identified from the predecessor of $t$ on $\pi(u, t)$.
	\item Since $x$ has a strictly smaller distance pair from $s$ than $t$, we have $x \in S_s$, and the first edge of $\pi(s, x)$ is $(s, u)$.
\end{enumerate}

Accordingly, for each ordered pair $(x, u)$, let $C[x, u]$ be the list of sources $s \ne x$ such that $x \in S_s$ and the first edge of $\pi(s, x)$ is $(s, u)$. When $H[u].\topop$ improves (with top vertex $t$), $u$ looks up the predecessor $x$ of $t$ on the current tentative $u$--$t$ path and notifies only the sources $s \in C[x, u]$.

With this pruning, the total cost of Report is bounded by $O(nm)$:
\begin{itemize}
	\item For a fixed vertex $x$, each source $s \ne x$ has at most one first edge on $\pi(s, x)$, so $s$ belongs to at most one list $C[x, u]$. Hence $\sum_{u \in V} |C[x, u]| \le n - 1$.
	\item Scanning $C[x, u]$ occurs when $u$ reports a candidate $t$ via an outgoing edge $e = (x, t)$ of $x$, and each pair $(u, e) \in V \times E$ triggers a scan at most once across all iterations (Lemma~\ref{lem:once}).
\end{itemize}
Thus, each source $s$ is notified via Additional Report for a given edge $e$ at most once in total, giving an $O(nm)$ bound.

\section{Report-and-Run (R\&R)}\label{sec:rr}

\subsection{Algorithm and Pseudocode}\label{sec:rr-alg}

The R\&R algorithm maintains the following variables:
\begin{itemize}
	\item $D[s, v]$: tentative distance pair from $s$ to $v$ (initially $\infty$).
	\item $\settled[s, v]$: boolean flag indicating whether $v$ is settled from $s$ (initially $\texttt{false}$).
	\item $L[s]$: list of vertices settled from $s$, in increasing order of $\kappa(s, \cdot)$. $S_s$ denotes the vertex set in $L[s]$.
	\item $H[s]$: stack of candidate keys $(D[s, v], v)$ (recorded at insertion), strictly decreasing from bottom to top.\footnote{For an empty stack, $\topop$ returns $\infty$. For a finite key $a = ((d, \ell), v)$, $a.\vtx$ denotes $v$.}
	\item $\ptr[e]$: for edge $e = (s, u) \in E$, the index of the next vertex in $L[u]$ to report to $s$ (initially $0$).
	\item $Q$: stack of sources whose current stack tops are awaiting processing in Additional Report.\footnote{Extraction order from $Q$ is arbitrary.}
\end{itemize}

The procedures \texttt{Relax}, \texttt{Settle}, $\texttt{Offer}[Q]$, and \texttt{Report} access the input graph and the arrays, lists, and stacks initialized by \texttt{R\&R} as shared state; $Q$ is passed by reference to $\texttt{Offer}[Q](s, t)$. Pseudocode is given in Algorithms~\ref{alg:rr-sub} and~\ref{alg:rr}.

\begin{algorithm}[H]
\caption{Subroutines for R\&R}
\label{alg:rr-sub}
\begin{lstlisting}
Relax(s, x, t):
	if settled[s, t]: return
	d = D[s, x] + (w(x, t), 1)
	if d < D[s, t]:
		D[s, t] = d

// Settle vertex x from s and pop settled top entries from H[s]
Settle(s, x):
	settled[s, x] = true
	L[s].append(x)
	for each edge e = (x, t):
		Relax(s, x, t)
	while H[s] is nonempty and settled[s, H[s].top().vertex]:
		H[s].pop()

// Push candidate to H[s] and s to Q if it improves H[s].top()
Offer[Q](s, t):
	if settled[s, t]: return
	a = (D[s, t], t)
	if a < H[s].top():
		H[s].push(a)
		Q.push(s)
\end{lstlisting}
\end{algorithm}

\begin{algorithm}[H]
\caption{Report-and-Run}
\label{alg:rr}
\begin{lstlisting}
Report():
	Q = empty stack
	for each edge e = (s, u): // Initial Report
		while ptr[e] < |L[u]| and settled[s, L[u][ptr[e]]]:
			ptr[e] += 1
		if ptr[e] < |L[u]|:
			Offer[Q](s, L[u][ptr[e]])
		else if H[u] is nonempty:
			Offer[Q](s, H[u].top().vertex)

	while Q is nonempty: // Additional Report
		u = Q.pop()
		t = H[u].top().vertex
		for each incoming edge (s, u):
			Offer[Q](s, t)

R&R(G):
	D = Matrix(n, n, infinity)
	settled = Matrix(n, n, false)
	L[s] = empty list for each s
	H[s] = empty stack for each s
	ptr[e] = 0 for each edge e
	for s in V:
		D[s, s] = (0, 0)
		Settle(s, s)

	for r = 1,...,n - 1:
		Report()
		for s in V: // Run
			if H[s] is nonempty:
				Settle(s, H[s].top().vertex)
	return the distance coordinate of D
\end{lstlisting}
\end{algorithm}

\subsection{Correctness of R\&R}\label{sec:rr-correctness}

In Lemmas~\ref{lem:report-base} and~\ref{lem:path-prop}, assume that at the start of iteration $r$ ($1 \le r < n$), for each source $v \in V$, $L[v]$ holds the first $r$ vertices reachable from $v$ in increasing order of $\kappa(v, \cdot)$ (or all of them if fewer than $r$), and that $D[v, w] = \delta(v, w)$ for every $w \in S_v$. Let $\kappa_s^* \coloneq \min_{v \notin S_s} \kappa(s, v)$.\footnote{We take $\min \emptyset = \infty$.}

\begin{lemma}[Termination and Lower Bound]\label{lem:report-base}
When $D, L, \settled$ are unchanged during Report and all pushes onto $H$ and $Q$ are performed by $\texttt{Offer}[Q]$, \texttt{Report} terminates, and at termination $H[s].\topop \ge \kappa_s^*$ for every $s \in V$.
\end{lemma}

\begin{proof}
During Report, $D$ and $L$ do not change. For each fixed $s$, the keys $(D[s, t], t)$ pushed onto $H[s]$ by \texttt{Offer} strictly decrease among at most $n$ finite candidates. Hence the number of pushes onto $Q$ is finite, and \texttt{Report} terminates.

Moreover, at the start of the iteration, \texttt{Settle} ensures that the top vertex of any nonempty $H[s]$ does not belong to $S_s$, and during Report \texttt{Offer} pushes only vertices $t \notin S_s$. Since $D[s, v] \ge \delta(s, v)$ by relaxation, $H[s].\topop \ge \kappa_s^*$ holds at termination.
\end{proof}

\begin{lemma}[Prefix Property on Shortest Paths]\label{lem:path-prop}
For a vertex $t$ satisfying $\kappa(s, t) = \kappa_s^* < \infty$ and any vertex $v$ on a shortest path $\pi(s, t)$ from $s$ to $t$, if $t \notin S_v$, then
\[
	S_v = S_s, \qquad \kappa(v, t) = \kappa_v^*, \qquad D[v, t] = \delta(v, t).
\]
\end{lemma}

\begin{proof}
For any vertex $z$ with $\kappa(v, z) < \kappa(v, t)$, since $\delta(s, z) \le \delta(s, v) + \delta(v, z)$ and $\delta(s, t) = \delta(s, v) + \delta(v, t)$, the shared vertex-ID tie-break yields $\kappa(s, z) < \kappa(s, t) = \kappa_s^*$ and hence $z \in S_s$. Thus, if $t \notin S_v$, then $S_v \subseteq S_s$, and since $|S_v| = |S_s| = r$, we obtain $S_v = S_s$ and $\kappa(v, t) = \kappa_v^*$. Furthermore, the predecessor of $t$ on $\pi(s, t)$ has a strictly smaller distance pair from $v$ than $t$, so it is already in $S_v$ and its outgoing edges have been relaxed, giving $D[v, t] = \delta(v, t)$.
\end{proof}

\begin{lemma}[Correctness of R\&R]\label{lem:rr-correct}
In each iteration $r \in \{1, \ldots, n - 1\}$ of R\&R, \texttt{Report} terminates with $H[s].\topop = \kappa_s^*$ for every source $s \in V$. Moreover, after $r - 1$ iterations ($1 \le r \le n$), for each source $s \in V$, $L[s]$ holds the first $r$ vertices reachable from $s$ in increasing order of $\kappa(s, \cdot)$ (or all of them if fewer than $r$), and $D[s, v] = \delta(s, v)$ for every $v \in S_s$.
\end{lemma}

\begin{proof}
We use induction on $r \in \{1, \ldots, n\}$. For $r = 1$, each $s \in V$ has $L[s] = [s]$ and $D[s, s] = (0, 0) = \delta(s, s)$, so the claim holds.

Assume that the stated conditions on $L$ and $D$ hold at the start of iteration $r$ ($1 \le r < n$). By Lemma~\ref{lem:report-base}, \texttt{Report} terminates, and at termination $H[s].\topop \ge \kappa_s^*$ for every $s \in V$.

We show equality, $H[s].\topop = \kappa_s^*$. If $\kappa_s^* = \infty$, this is immediate. Otherwise, let $t$ satisfy $\kappa(s, t) = \kappa_s^* < \infty$, and let $\pi(s, t) = (p_0, \ldots, p_\ell)$ with $p_0 = s$ and $p_\ell = t$. We prove by backward induction on $i = \ell, \ldots, 0$ that $t \in S_{p_i}$ or $H[p_i].\topop = \kappa(p_i, t)$ at the end of Report.

The base case $i = \ell$ holds since $t \in S_t$. Now suppose $i < \ell$ and $t \notin S_{p_i}$, and set $u = p_{i + 1}$. By Lemma~\ref{lem:path-prop}, we have $S_{p_i} = S_s$, $\kappa(p_i, t) = \kappa_{p_i}^*$, and $D[p_i, t] = \delta(p_i, t)$.
\begin{itemize}
	\item \textbf{Case $t \in S_u$:} Every vertex preceding $t$ in $L[u]$ belongs to $S_{p_i}$, so Initial Report calls $\texttt{Offer}[Q](p_i, t)$ via edge $(p_i, u)$.
	\item \textbf{Case $t \notin S_u$:} We have $S_u = S_{p_i}$ and $\kappa(u, t) = \kappa_u^*$, and by the induction hypothesis $H[u].\topop = \kappa_u^*$ at the end of Report. If $H[u].\topop = \kappa_u^*$ already holds when edge $(p_i, u)$ is processed in Initial Report, then $\ptr[(p_i, u)] = |L[u]|$ and $H[u].\topop.\vtx = t$ is offered immediately. Otherwise, $H[u].\topop$ is subsequently updated to the minimum key $\kappa_u^*$ and never changes thereafter; when $u$ is later popped from $Q$ in Additional Report, $\texttt{Offer}[Q](p_i, t)$ is called via the incoming edge $(p_i, u)$.
\end{itemize}
In either case, since $D[p_i, t] = \delta(p_i, t)$, we have $H[p_i].\topop \le \kappa(p_i, t) = \kappa_{p_i}^*$. Setting $i = 0$ gives $H[s].\topop = \kappa_s^*$.

In the subsequent Run phase, each source $s \in V$ with $\kappa_s^* < \infty$ settles $t = H[s].\topop.\vtx$, which satisfies $\kappa(s, t) = \kappa_s^*$ with $D[s, t] = \delta(s, t)$, so the stated conditions on $L$ and $D$ hold for $r + 1$.
\end{proof}

Setting $r = n$ in Lemma~\ref{lem:rr-correct} establishes the correctness of R\&R. The complexity of R\&R on constant-degree graphs is shown in Appendix~\ref{app:rr-complexity}.

\section{Pruned Report-and-Run (PR\&R) and Correctness}\label{sec:prr}

\subsection{Algorithm Description and Pseudocode}\label{sec:alg-desc}

To implement the idea of Section~\ref{sec:intuition}, we add the following variables to the R\&R algorithm:
\begin{itemize}
	\item $P[s, t]$: predecessor of $t$ on the tentative $s$--$t$ path.\footnote{Both $P[s, t]$ and $S[s, t]$ are initially undefined. Since $D[s, t] = \infty$ initially, the first relaxation comparison $(d, x) < (D[s, t], P[s, t])$ is decided by the first coordinate alone, so the initial value of $P[s, t]$ is never compared.}
	\item $S[s, t]$: successor of $s$ on the tentative $s$--$t$ path.
	\item $C[x, u]$: list of sources $s \in V \setminus \{x\}$ with $x \in S_s$ and $S[s, x] = u$. Whenever $x$ is settled from $s \ne x$, we append $s$ to $C[x, S[s, x]]$.
\end{itemize}

We implement each $H[s]$ ($s \in V$) and $Q$ as a \emph{deletable stack} over $V$: a doubly linked list paired with a vertex-indexed array of node pointers (null when absent), using $O(n)$ space per stack and supporting membership testing, push, pop, and deletion by vertex ID (\texttt{removeVertex}) in $O(1)$ time. For $H[s]$, membership (\texttt{t in H[s]}) and deletion are indexed by the vertex component $t$ of each key $(D[s, t], t)$. To keep the space complexity $O(n^2 + m)$, before pushing $(D[s, t], t)$ onto $H[s]$, we delete any existing entry for $t$, and we push a source onto $Q$ only if it is not already present.

\textbf{Tie-breaking.}
In $\texttt{Relax}(s, x, t)$, for the candidate distance pair $d = D[s, x] + (w(x, t), 1)$, we update $D[s, t]$, $P[s, t]$, and $S[s, t]$ if $(d, x) < (D[s, t], P[s, t])$; that is, ties in distance pairs are broken in favor of the smaller predecessor ID, matching the unique shortest path $\pi(s, t)$ defined in Section~\ref{sec:overview}.

In Additional Report, when a source $u$ is popped from $Q$, we retrieve its current top vertex $t = H[u].\topop.\vtx$ and its predecessor $x = P[u, t]$, and report $t$ only to the sources $s \in C[x, u]$ instead of along all incoming edges of $u$. Pseudocode for PR\&R is given in Algorithms~\ref{alg:prr-sub} and~\ref{alg:prr-main}. Highlighted lines indicate changes and additions relative to R\&R.

\begin{algorithm}[H]
\caption{Subroutines for PR\&R (changes from Algorithm~\ref{alg:rr-sub} highlighted)}
\label{alg:prr-sub}
\begin{lstlisting}
Relax(s, x, t):
	if settled[s, t]: return
	d = D[s, x] + (w(x, t), 1)
(*@\hl@*)	if (d, x) < (D[s, t], P[s, t]):
		D[s, t] = d
(*@\hl@*)		P[s, t] = x
(*@\hl@*)		S[s, t] = (s == x ? t : S[s, x])

// Settle vertex x from s and pop settled top entries from H[s]
Settle(s, x):
	settled[s, x] = true
	L[s].append(x)
(*@\hl@*)	if s != x:
(*@\hl@*)		C[x, S[s, x]].append(s)
	for each edge e = (x, t):
		Relax(s, x, t)
	while H[s] is nonempty and settled[s, H[s].top().vertex]:
		H[s].pop()

// Push candidate to H[s] and s to Q if it improves H[s].top()
Offer[Q](s, t):
	if settled[s, t]: return
	a = (D[s, t], t)
	if a < H[s].top():
(*@\hl@*)		if t in H[s]:
(*@\hl@*)			H[s].removeVertex(t)
		H[s].push(a)
(*@\hl@*)		if s not in Q:
			Q.push(s)
\end{lstlisting}
\end{algorithm}

\begin{algorithm}[H]
\caption{Pruned Report-and-Run (changes from Algorithm~\ref{alg:rr} highlighted)}
\label{alg:prr-main}
\begin{lstlisting}
Report():
(*@\hl@*)	Q = empty deletable stack
	for each edge e = (s, u): // Initial Report
		while ptr[e] < |L[u]| and settled[s, L[u][ptr[e]]]:
			ptr[e] += 1
		if ptr[e] < |L[u]|:
			Offer[Q](s, L[u][ptr[e]])
		else if H[u] is nonempty:
			Offer[Q](s, H[u].top().vertex)

	while Q is nonempty: // Additional Report
		u = Q.pop()
		t = H[u].top().vertex
(*@\hl@*)		x = P[u, t]
(*@\hl@*)		for s in C[x, u]:
			Offer[Q](s, t)

(*@\hl@*)PR&R(G):
	D = Matrix(n, n, infinity)
(*@\hl@*)	P, S = Matrix(n, n, undefined)
	settled = Matrix(n, n, false)
	L[s] = empty list for each s
(*@\hl@*)	H[s] = empty deletable stack for each s
(*@\hl@*)	C[x, u] = empty list for each (x, u)
	ptr[e] = 0 for each edge e
	for s in V:
		D[s, s] = (0, 0)
		Settle(s, s)

	for r = 1,...,n - 1:
		Report()
		for s in V: // Run
			if H[s] is nonempty:
				Settle(s, H[s].top().vertex)
(*@\hl@*)	return P  // and the distance coordinate of D if available
\end{lstlisting}
\end{algorithm}

\subsection{Correctness of PR\&R}\label{sec:prr-correctness}

\begin{lemma}[Correctness of Pruning]\label{lem:pruning}
Assume that at the start of iteration $r$ ($1 \le r < n$), for each source $v \in V$, $L[v]$ holds the first $r$ vertices reachable from $v$ in increasing order of $\kappa(v, \cdot)$ (or all of them if fewer than $r$), $D[v, w] = \delta(v, w)$ for every $w \in S_v$, and $P[v, w], S[v, w]$ match the predecessor of $w$ and the successor of $v$ on $\pi(v, w)$ for every $w \in S_v \setminus \{v\}$.

If vertices $s, u, t \in V$ satisfy $\kappa(s, t) = \kappa_s^* < \infty$, $\kappa(u, t) = \kappa_u^* < \infty$, and the first edge of $\pi(s, t)$ is $(s, u)$, then throughout Report in iteration $r$,
\[
	s \in C[P[u, t], u].
\]
That is, the notification of $t$ from $u$ to $s$ is not pruned during Additional Report.
\end{lemma}

\begin{proof}
For $s$ and $u$, every vertex with a smaller distance pair than $t$ is already settled from $s$ and $u$, respectively. Hence the tentative distance pairs $D[s, t]$ and $D[u, t]$ equal the true distance pairs, and by the tie-breaking rule of \texttt{Relax}, $P$ and $S$ at $(s, t)$ and $(u, t)$ already agree with $\pi(s, t)$ and $\pi(u, t)$. Therefore, as observed in Section~\ref{sec:intuition}, $x = P[u, t]$ satisfies $x \in S_s$ and $S[s, x] = u$, giving $s \in C[x, u]$.
\end{proof}

\begin{lemma}[Correctness of PR\&R]\label{lem:report}
In each iteration $r \in \{1, \ldots, n - 1\}$ of PR\&R, \texttt{Report} terminates with $H[s].\topop = \kappa_s^*$ for every source $s \in V$. Moreover, after $r - 1$ iterations ($1 \le r \le n$), for each source $s \in V$, $L[s]$ holds the first $r$ vertices reachable from $s$ in increasing order of $\kappa(s, \cdot)$ (or all of them if fewer than $r$), $D[s, v] = \delta(s, v)$ for every $v \in S_s$, and $P[s, v], S[s, v]$ match the predecessor of $v$ and the successor of $s$ on $\pi(s, v)$ for every $v \in S_s \setminus \{s\}$.
\end{lemma}

\begin{proof}
We use the same induction on $r \in \{1, \ldots, n\}$ and backward induction along the shortest path $\pi(s, t) = (p_0, \ldots, p_\ell)$ as in Lemma~\ref{lem:rr-correct}. The only differences from R\&R are the following two points:
\begin{itemize}
	\item \textbf{Deletions in the deletable stack:} The number of deletions of existing entries is amortized against the number of pushes, and the property that $H[s].\topop$ strictly decreases is preserved; hence Lemma~\ref{lem:report-base} continues to hold.
	\item \textbf{Pruning in Additional Report:} When $t \notin S_u$ and $H[u].\topop$ is updated to $\kappa_u^*$ after edge $(p_i, u)$ is processed in Initial Report, the recipients notified upon popping $u$ from $Q$ are restricted to $C[P[u, t], u]$; however, Lemma~\ref{lem:pruning} guarantees $p_i \in C[P[u, t], u]$, so $\texttt{Offer}[Q](p_i, t)$ is still called.
\end{itemize}
In the subsequent Run phase, each source $s \in V$ with $\kappa_s^* < \infty$ settles $t = H[s].\topop.\vtx$, which satisfies $\kappa(s, t) = \kappa_s^*$. Since $D[s, t] = \delta(s, t)$ and $P[s, t], S[s, t]$ agree with $\pi(s, t)$, the stated conditions on $L, D, P, S$ hold for $r + 1$.
\end{proof}

Setting $r = n$ in Lemma~\ref{lem:report} establishes the correctness of PR\&R.

\section{Complexity and Models of Computation}\label{sec:complexity}

Excluding advances of $\ptr[e]$, initializing $Q$ and running Initial Report take $O(n + m)$ time per iteration and $O(n(n + m))$ time overall. Since each $\ptr[e]$ moves monotonically from $0$ to at most $n$, advancing $\ptr[e]$ takes $O(nm)$ time in total. In Run, scanning the sources takes $O(n)$ time per iteration, and for each source every vertex is settled and its outgoing edges relaxed at most once, giving $O(n(n + m))$ time overall. Initializing the data structures takes $O(n^2 + m)$ time. Combining these bounds, the total running time outside Additional Report is $O(n(n + m))$.

\begin{lemma}[Additional Report Bound]\label{lem:once}
Across all iterations, for each pair $(u, e) \in V \times E$ with $e = (x, t)$, the list $C[x, u]$ is scanned at most once during Additional Report for $(u, e)$.
\end{lemma}

\begin{proof}
Conceptually, view $H[u]$ as initialized with every $t \in V$ having key $\infty$, and treat entries popped in \texttt{Settle} as having key $-\infty$. Since $H[u]$ is strictly decreasing from bottom to top, each push of $t$ by \texttt{Offer} strictly decreases the key of $t$. Associate each such decrease with the pair $(u, e)$ determined by $x = P[u, t]$ and $e = (x, t)$ at that time. Because edge $e$ is relaxed at most once for source $u$, at most one key corresponds to $P[u, t] = x$, so no pair $(u, e)$ is associated more than once. Moreover, each scan of $C[x, u]$ upon popping $u$ from $Q$ in Additional Report corresponds to a push of $t$ onto $H[u]$ since the previous pop of $u$ in that \texttt{Report} call (or since the start of the call if $u$ has not yet been popped). Thus each pair $(u, e)$ triggers a scan at most once.
\end{proof}

Let $C^*[x, u]$ denote the list $C[x, u]$ at termination. As observed in Section~\ref{sec:intuition}, $\sum_{u \in V} |C^*[x, u]| \le n - 1$ for every $x \in V$. By Lemma~\ref{lem:once}, the total time spent in Additional Report is
\[
	O\left(\sum_{e = (x, t) \in E} \sum_{u \in V} (1 + |C^*[x, u]|)\right) = O(nm).
\]
Hence the total running time is $O(n(n + m))$.

For space complexity, $D, P, S, \settled, L$, and the table of pointers into $H[s]$ use $O(n^2)$ space. The $n \times n$ table of lists $C[x, u]$ and all of their elements also take $O(n^2)$ space. Since each $H[s]$ contains every vertex at most once, $\sum_{s \in V} |H[s]| \le n^2$. Finally, $Q$ has size at most $n$, and the graph and $\ptr$ take $O(n + m)$ space. Thus the total space complexity is $O(n^2 + m)$.

\subsection{Implementation under the Path-Comparison Model}
Following the path-comparison model of Karger, Koller, and Phillips~\cite[Definition~6]{kkp}, edge weights are accessed solely through a comparison oracle that compares the weights of two paths.

We represent each finite distance pair $D[s, t]$ as a pair consisting of a path $\rho$ and its hop count $\ell$. Path representations are defined recursively by
\[
	\rho ::= (v) \mid (u, v) \mid (\operatorname{ref}(\rho_1), \operatorname{ref}(\rho_2)),
\]
where $(v)$ is the empty path at vertex $v$, $(u, v)$ is the single-edge path for $(u, v) \in E$ (stored by edge ID), and $\operatorname{ref}$ is a pointer to a path representation; the third form represents the concatenation $\rho_1 \circ \rho_2$ when the endpoint of $\rho_1$ matches the start of $\rho_2$. By storing the endpoints of each path, $\rho_1 \circ \rho_2$ can be constructed in $O(1)$ time.

The path constructed in $\texttt{Relax}(s, x, t)$ has the form
\[
	\rho = \pi(s, x) \circ (x, t).
\]
Because $D[s, x]$ never changes once $x$ is settled from $s$, the referenced path $\pi(s, x)$ is immutable. Only $D$ and $H$ hold tentative paths: each finite entry of $D[s, t]$ ($t \ne s$) and $H[s]$ directly stores a pointer to a settled path together with an edge $(x, t)$, overwriting it on updates and discarding it on deletion.\footnote{$D[s, s]$ stores $(s)$ and unreachable entries store $\infty$.} Constructing and copying a path representation each take $O(1)$ time, preserving both the time and space bounds.

Thus every path comparison in \texttt{Relax} and \texttt{Offer} can be carried out via the comparison oracle, with $\infty$ representing the absence of a path and standard lexicographic comparisons on hop counts and vertex IDs used for tie-breaking. Since path comparisons occur only in \texttt{Relax} and \texttt{Offer}, the analysis above shows that the algorithm performs $O(nm)$ path-length comparisons.

\subsection{Negative Weights in the Path-Comparison Model}\label{sec:negative}

We apply Johnson's reweighting~\cite[Lemma~2]{johnson} in reverse: in a graph with no negative-weight cycle, define $\phi(v) = \min_{z \in V} \dist(v, z)$, using walks starting at $v$ rather than ending at $v$. For every edge $(u, v) \in E$, we have $\phi(u) \le w(u, v) + \phi(v)$, so the reweighted edge weights
\[
	w'(u, v) = w(u, v) + \phi(v) - \phi(u)
\]
are non-negative and preserve shortest paths for all pairs of vertices. Note that $\phi$ and $w'$ are defined solely for analysis and cannot be computed explicitly in the path-comparison model. By slight abuse of notation, we also write $w(\rho)$ and $w'(\rho)$ for the total weight of a walk $\rho$ under $w$ and $w'$, respectively.

\paragraph{Paths representing potentials.}
We apply the dynamic programming formulation of the Bellman--Ford algorithm~\cite[Section~5]{bellman}\cite[Section~8.7]{erickson} in reverse: let $\sigma_v^{(i)}$ denote a minimum-weight walk starting at $v$ with at most $i$ edges. We define $\sigma_v^{(i)}$ for $i = 0, \ldots, n$ as
\[
	\sigma_v^{(0)} = (v), \qquad
	\sigma_v^{(i)} = \min_w \left(
		\{\sigma_v^{(i - 1)}\}
		\cup
		\{(v, z) \circ \sigma_z^{(i - 1)} \mid (v, z) \in E\}
	\right) \quad (i \ge 1),
\]
where $\min_w$ selects a minimum-weight walk using the comparison oracle with a fixed tie-breaking rule. If $G$ contains no negative-weight cycle, then $\sigma_v \coloneq \sigma_v^{(n - 1)}$ satisfies $w(\sigma_v) = \phi(v)$. For each $(i, v)$, we store the chosen walk either as a pointer to a walk from iteration $i - 1$ or as a pair consisting of a single edge and a pointer to a walk from iteration $i - 1$. By the standard analysis of Bellman--Ford, this preprocessing takes $O(n(n + m))$ time, $O(n^2)$ space, and $O(nm)$ path-length comparisons. Moreover, $G$ contains a negative-weight cycle if and only if some walk weight strictly decreases in the $n$-th iteration of the dynamic program.

\paragraph{Comparing reweighted paths.}
For any two paths $\rho_1 : s \leadsto u$ and $\rho_2 : s \leadsto v$ sharing the same source $s$, the standard argument for Johnson's reweighting gives
\begin{equation}\label{eq:reweight}
\begin{aligned}
	w'(\rho_1) \le w'(\rho_2)
	& \iff w(\rho_1) + \phi(u) \le w(\rho_2) + \phi(v)\\
	& \iff w(\rho_1 \circ \sigma_u) \le w(\rho_2 \circ \sigma_v).
\end{aligned}
\end{equation}
Each path on the right-hand side can be formed in $O(1)$ time by pairing references to two path representations.\footnote{Even if vertices repeat after concatenation, the result is a walk permitted in Karger, Koller, and Phillips~\cite[Definition~7 and Fact~4.2]{kkp}.} For hop-count tie-breaking, however, we use the hop counts of $\rho_1$ and $\rho_2$ prior to concatenation.

Since every path-length comparison in \texttt{PR\&R} is between two paths from the same source, we can run the same algorithm as in the non-negative case using this comparison. Self-loops are kept until after negative-cycle detection and removed thereafter. Including preprocessing, the algorithm runs in $O(n(n + m))$ time and $O(n^2 + m)$ space, performing $O(nm)$ path-length comparisons. This completes the proof of Theorem~\ref{thm:main}.

\begin{corollary}\label{cor:negative}
In the comparison--addition model, there is a deterministic $O(n(n + m))$-time, $O(n^2 + m)$-space algorithm that, given a real-weighted directed graph, either detects a negative-weight cycle or solves APSP (outputting the distance matrix).
\end{corollary}

\begin{proof}
In the algorithm above, also maintain the original weight of each path and evaluate the reweighted comparison~\eqref{eq:reweight} directly via addition and comparison. The original path weights are returned as the distance matrix.
\end{proof}

\section{Variations}\label{sec:discussion}

In this section, we assume that the input directed graph has non-negative real edge weights (in the comparison--addition model). Section~\ref{sec:prr-topk-extension} finds the $k$ nearest vertices from each source; Sections~\ref{sec:prr-certified-blocking} and~\ref{sec:deferred-prr} give full-APSP variants (which also extend to arbitrary real weights after the preprocessing of Section~\ref{sec:negative}), namely the Bulldoze variation and the Double-Pruned variation.

\subsection{Finding the \texorpdfstring{$k$}{k} Nearest Vertices with PR\&R}\label{sec:prr-topk-extension}

For a given integer $1 \le k \le n$, to find up to $k$ reachable vertices from each source $s$ (including $s$) in increasing order of $\kappa(s, \cdot)$, we truncate \texttt{PR\&R} after the first $k - 1$ iterations. Let $S_s^{(k)}$ be the set of vertices settled from source $s$ at truncation, and let $\deg^+(x)$ denote the out-degree of vertex $x$. Define
\[
	M_k = \sum_{s \in V} \sum_{x \in S_s^{(k)}} \deg^+(x).
\]

\begin{lemma}\label{lem:prr-topk-work}
Settling each source from itself and running the first $k - 1$ iterations of \texttt{PR\&R} take $O(k(n + m) + M_k)$ time, excluding array initialization. In particular, if the maximum out-degree is constant, the running time is $O(nk)$ regardless of the maximum in-degree.
\end{lemma}

\begin{proof}
Each edge pointer advances at most $k$ times, so Initial Report takes $O(km)$ time. The total number of outgoing-edge relaxations is $M_k$, which also bounds the number of operations on $H$ and $Q$ by $O(M_k)$. Letting $C^{(k)}[x, u]$ denote the list $C[x, u]$ at truncation, Lemma~\ref{lem:once} implies that the total cost of Additional Report is
\[
	O\left(M_k + \sum_{(x, t) \in E} \sum_{u \in V} |C^{(k)}[x, u]|\right) = O(M_k),
\]
since each settled pair $(s, x)$ contributes to at most one list $C^{(k)}[x, u]$. Adding the $O(nk)$ cost of scanning sources and producing output gives the bound.
\end{proof}

It remains to avoid the $O(n^2)$ initialization cost of the data structures. To this end, we replace each row of $D, P, S, \settled, C$\footnote{$C[x, u]$ is stored in row $u$ under key $x$.} and the node-pointer array of each $H[s]$ with a dictionary that does not insert absent keys on lookup. Letting $\Delta$ be the maximum out-degree, each dictionary stores at most $O(1 + k\Delta)$ entries. This yields three implementations:
\begin{itemize}
	\item \textbf{$O(1)$-time memory allocation and $O(n^2)$ space:}
	Implement each dictionary with a sparse set~\cite{briggs-torczon}. Assuming uninitialized memory can be allocated in $O(1)$ time, this runs in deterministic $O(k(n + m) + M_k)$ time ($O(nk)$ time for constant maximum out-degree) and $O(n^2)$ space.

	\item \textbf{Word-RAM model with $k\Delta = (\log n)^{O(1)}$:}
	Using word-RAM operations (with word length $\Theta(\log n)$) on vertex identifiers, indices, and dictionary keys, implement each dictionary via the dynamic integer dictionary of P\v{a}tra\c{s}cu and Thorup~\cite{patrascu-thorup}. Each dictionary uses $O(1 + k\Delta)$ space with deterministic $O(1)$ lookup and update, giving deterministic $O(k(n + m) + M_k)$ time and $O(m + nk + M_k)$ space ($O(nk)$ time and space for constant maximum out-degree).

	\item \textbf{Randomized hashing:}
	Implement each dictionary with a hash table supporting $O(1)$ expected lookup and update, yielding $O(k(n + m) + M_k)$ expected time and $O(m + nk + M_k)$ worst-case space ($O(nk)$ expected time and $O(nk)$ worst-case space for constant maximum out-degree).
\end{itemize}

\subsection{Bulldoze Variation}\label{sec:prr-certified-blocking}

In the basic PR\&R algorithm, each iteration settles only one vertex per source. However, whenever the next vertex to settle can be determined solely from the settled lists $L$ of neighboring sources, exploration can continue without invoking Report. We therefore modify PR\&R so that each source settles vertices consecutively for as long as possible. Once all vertices reachable from a source $s$ are found to be settled, we mark $s$ as finished.

\textbf{Bulldoze Phase.}
For each outgoing edge $e = (s, u)$ of a source $s$, advance $\ptr[e]$ to find the first vertex $v \in L[u] \setminus S_s$, and classify $e$ into three cases:
\begin{itemize}
	\item \textbf{Found:} Such a vertex $v$ exists.
	\item \textbf{Done:} No such vertex exists and $u$ is finished.
	\item \textbf{NotFound:} No such vertex exists and $u$ is unfinished.
\end{itemize}
If all outgoing edges are \textbf{Done}, we mark $s$ as finished. Otherwise, if no outgoing edge is \textbf{NotFound}, we call \texttt{Settle} on the \textbf{Found} vertex $v$ minimizing $(D[s, v], v)$. For each unfinished source in turn, we repeat this step until an outgoing edge is \textbf{NotFound} or the source becomes finished.

\textbf{Report-and-Run Phase.}
If any unfinished sources remain after the Bulldoze Phase, let
\[
	r = \min_{s\text{ unfinished}} |L[s]|, \qquad
	A = \{s \in V \mid s\text{ is unfinished and } |L[s]| = r\}.
\]
We run the Report procedure of PR\&R restricted to $A$: Initial Report scans only outgoing edges of sources in $A$, and Additional Report calls \texttt{Offer} only on sources in $C[x, u] \cap A$. After Report terminates, for each $s \in A$, we call \texttt{Settle} on $H[s].\topop.\vtx$ if $H[s]$ is nonempty, and mark $s$ as finished otherwise.

We alternate the Bulldoze Phase and the Report-and-Run Phase until all sources are finished.

\textbf{Correctness.}
Let $t$ be the next vertex to settle from a source $s$, and let $(s, u)$ be the first edge of $\pi(s, t)$. As in the proof of Lemma~\ref{lem:path-prop}, every vertex settled from $u$ before $t$ belongs to $S_s$.

In the Bulldoze Phase, when no outgoing edge of $s$ is \textbf{NotFound}, we must have $t \in S_u$, so $t$ is the minimum candidate among the \textbf{Found} vertices. Since the predecessor of $t$ on $\pi(s, t)$ is already settled from $s$, $D[s, t], P[s, t], S[s, t]$ already match $\pi(s, t)$, and hence the minimum \textbf{Found} vertex can be settled directly. If all outgoing edges are \textbf{Done}, no unsettled reachable vertex exists.

In the Report-and-Run Phase, take $s \in A$ and consider any vertex $v$ on $\pi(s, t)$ with $t \notin S_v$. Then $S_v \subseteq S_s$, and since $v$ is unfinished, $|S_v| \ge r = |S_s|$, giving $S_v = S_s$ and $v \in A$. Thus the Additional Report propagation needed to settle $t$ is self-contained within $A$, and correctness follows by the same argument as in Lemmas~\ref{lem:pruning} and~\ref{lem:report}.

\textbf{Complexity.}
In each Report-and-Run Phase, every source in $A$ settles a vertex or becomes finished, so $r$ strictly increases and the outer loop runs at most $n$ times. Because this variant only reorders vertex settlements, Lemma~\ref{lem:once} continues to hold. By the same analysis as in Section~\ref{sec:complexity}, the algorithm runs in $O(n(n + m))$ time and $O(n^2 + m)$ space.

\subsection{Double-Pruned Variation}\label{sec:deferred-prr}

In PR\&R, every call to $\texttt{Settle}(s, x)$ relaxes all outgoing edges of $x$. However, since Report identifies the last edge $(x, t)$ of the shortest path to the next vertex $t$ to settle, it suffices to relax only the reported edges. We therefore defer relaxations from \texttt{Settle} to Report.

To break ties when only the predecessor ID improves at an equal distance pair, \texttt{Offer} compares and stores the key $a = (D[s, t], t, P[s, t])$ lexicographically (with $a.\vtx = t$) at insertion time. In addition, for each outgoing edge $e$ scanned in Initial Report, we maintain a cache $\texttt{cache}[e]$ recording the last relaxed edge.\footnote{Initially \texttt{nil}.}

The changes relative to Algorithms~\ref{alg:prr-sub} and~\ref{alg:prr-main} are as follows:
\begin{itemize}
	\item \texttt{Settle} performs no edge relaxations.
	\item \texttt{Offer} includes the predecessor in the stack key.
	\item In Initial Report, when edge $e = (s, u)$ yields a candidate vertex $t$, instead of calling \texttt{Offer}, we call $\texttt{Try}[Q](s, s, u, e)$ if $t = u$, and $\texttt{Try}[Q](s, P[u, t], t, e)$ otherwise.
	\item In Additional Report, with $x = P[u, t]$, we call $\texttt{Try}[Q](s, x, t, \texttt{nil})$ for each $s \in C[x, u]$.
\end{itemize}

\texttt{Try} relaxes the reported edge $(x, t)$ only when relaxation is applicable, and then calls \texttt{Offer} (Algorithm~\ref{alg:prr-try}). The fourth argument $e$ is the edge through which Initial Report sent the notification; Additional Report passes \texttt{nil} and does not consult the cache.

\begin{algorithm}[H]
\caption{Relaxing a reported edge}
\label{alg:prr-try}
\begin{lstlisting}
Try[Q](s, x, t, e):
	if not settled[s, x] or settled[s, t]: return
	if e == nil or cache[e] != (x, t):
		Relax(s, x, t)
		if e != nil:
			cache[e] = (x, t)
	Offer[Q](s, t)
\end{lstlisting}
\end{algorithm}

Once $x$ is settled from $s$, $D[s, x]$ never changes, so repeatedly relaxing the same edge cannot improve $D, P, S$; we therefore skip relaxation when the cache matches. \texttt{Offer} is called regardless of whether $D[s, t]$ was updated.

\textbf{Correctness.}
During \texttt{Report}, each $(s, (x, t))$ with $x \in S_s$ yields a single fixed candidate key and every push strictly decreases $H[s].\topop$, so \texttt{Report} terminates. For the next vertex $t$ to settle from $s$ with last edge $(x, t)$ on $\pi(s, t)$, backward induction as in Lemma~\ref{lem:report} ensures that $(x, t)$ is reported to $s$. Since $x \in S_s$ and $t \notin S_s$, \texttt{Try} relaxes $(x, t)$ (or has already done so via the cache), establishing correctness.

\textbf{Complexity.}
\texttt{Try} runs in $O(1)$ time. Once $x$ is settled from $u$, $D[u, x]$ is fixed, so each source--edge pair $(u, e)$ produces a single key and causes at most one insertion into $H[u]$; hence the once-only property of Lemma~\ref{lem:once} still holds, and the running time remains $O(n(n + m))$ with $O(n^2 + m)$ space.

\textbf{Combining with the Bulldoze variation.}
The modifications in this section also apply to the Bulldoze variation of Section~\ref{sec:prr-certified-blocking}: for each candidate obtained in the Bulldoze Phase, we perform the guarded relaxation and cache update of \texttt{Try} (without calling \texttt{Offer}) under the same rule as in Initial Report before comparing keys.\footnote{In the Report-and-Run Phase, the Double-Pruned Report procedure is restricted to $A$.} Correctness and complexity follow by the same arguments as above.

\section{Comparison and Addition Counts}\label{sec:prr-operation-counts}

To evaluate the R\&R and PR\&R algorithms independently of hardware, this section quantitatively compares the numbers of finite real comparisons and real additions across the algorithms on random graphs.\footnote{Our benchmark code is available at \url{https://github.com/Vi24E/Pruned-Report-and-Run}.}

We test on random simple directed graphs $G(n, m)$ with $n$ vertices and average out-degree $\rho$ ($m = \rho n$ edges), obtained by sampling $m$ distinct ordered pairs uniformly without replacement from all $n(n - 1)$ non-loop arcs. Each edge weight is drawn independently and uniformly from $\{1, 2, \ldots, 10^9\}$ and divided by $2^{20}$. For each $(n, \rho)$, we run 16 trials with distinct random seeds and average the operation counts.

We count only primitive comparisons between finite real distances and additions of a distance and an edge weight, excluding all other operations such as vertex-ID, hop-count, or infinity comparisons. We compare Dijkstra's algorithm with an indexed binary heap (Dijkstra), R\&R, PR\&R, the Bulldoze variation of Section~\ref{sec:prr-certified-blocking} (Bulldoze), the Double-Pruned variation of Section~\ref{sec:deferred-prr} (D-Pruned), and their combination (Bull+DP). Tables~\ref{tab:ops-cmp} and~\ref{tab:ops-add} report the average comparison and addition counts normalized by $n^2$ for each $(n, \rho)$.

Across all tested configurations, all six implementations returned the same distance matrix. PR\&R uses fewer comparisons than R\&R in every configuration, and fewer than Dijkstra's algorithm for all $\rho \le 4$ as well as for $\rho = 8, n \ge 2048$. Consistent with the theoretical bounds, the normalized counts for Dijkstra's algorithm increase with $n$, whereas those for the R\&R family remain essentially constant. Bulldoze further reduces comparisons without changing the number of additions, whereas D-Pruned incurs more comparisons and additions than PR\&R at $\rho \in \{1.5, 2\}$ but fewer of both at $\rho \in \{4, 8\}$. Combining both techniques, Bull+DP achieves the fewest comparisons and additions in every tested configuration; for example, at $n = 4096, \rho = 8$, it reduces comparisons by about $41\%$ and additions by about $74\%$ compared with PR\&R.

\begin{table}[H]
\centering
\caption{Average finite real comparisons, normalized by $n^2$, on random directed graphs $G(n, \rho n)$.}\label{tab:ops-cmp}
\begin{tabular}{rrcccccc}
\toprule
$n$ & $\rho$ & Dijkstra & R\&R & PR\&R & Bulldoze & D-Pruned & Bull+DP \\
\midrule
1024 & 1.5 & 3.343 & 0.901 & 0.849 & 0.314 & 1.218 & 0.296 \\
	 & 2   & 7.954 & 2.685 & 2.428 & 1.313 & 2.929 & 1.130 \\
	 & 4   & 16.178 & 10.684 & 9.200 & 6.864 & 8.618 & 5.245 \\
	 & 8   & 20.702 & 25.325 & 21.182 & 18.097 & 17.294 & 13.092 \\
\midrule
2048 & 1.5 & 4.099 & 0.944 & 0.891 & 0.327 & 1.273 & 0.301 \\
	 & 2   & 9.212 & 2.685 & 2.439 & 1.281 & 2.935 & 1.082 \\
	 & 4   & 18.080 & 10.699 & 9.223 & 6.697 & 8.611 & 5.037 \\
	 & 8   & 22.722 & 25.349 & 21.197 & 17.702 & 17.233 & 12.621 \\
\midrule
4096 & 1.5 & 4.637 & 0.921 & 0.874 & 0.317 & 1.252 & 0.287 \\
	 & 2   & 10.568 & 2.732 & 2.481 & 1.324 & 2.991 & 1.116 \\
	 & 4   & 19.981 & 10.702 & 9.223 & 6.737 & 8.621 & 5.075 \\
	 & 8   & 24.755 & 25.434 & 21.252 & 17.607 & 17.236 & 12.460 \\
\bottomrule
\end{tabular}
\end{table}

\begin{table}[H]
\centering
\caption{Average real additions, normalized by $n^2$, on random directed graphs $G(n, \rho n)$.}\label{tab:ops-add}
\begin{tabular}{rrcccccc}
\toprule
$n$ & $\rho$ & Dijkstra & R\&R & PR\&R & Bulldoze & D-Pruned & Bull+DP \\
\midrule
1024 & 1.5 & 0.356 & 0.356 & 0.356 & 0.356 & 0.537 & 0.343 \\
	 & 2   & 0.755 & 0.755 & 0.755 & 0.755 & 0.987 & 0.643 \\
	 & 4   & 1.966 & 1.966 & 1.966 & 1.966 & 1.546 & 1.005 \\
	 & 8   & 3.991 & 3.991 & 3.991 & 3.991 & 1.697 & 1.105 \\
\midrule
2048 & 1.5 & 0.365 & 0.365 & 0.365 & 0.365 & 0.552 & 0.348 \\
	 & 2   & 0.758 & 0.758 & 0.758 & 0.758 & 0.987 & 0.637 \\
	 & 4   & 1.968 & 1.968 & 1.968 & 1.968 & 1.532 & 0.984 \\
	 & 8   & 3.989 & 3.989 & 3.989 & 3.989 & 1.654 & 1.056 \\
\midrule
4096 & 1.5 & 0.357 & 0.357 & 0.357 & 0.357 & 0.544 & 0.339 \\
	 & 2   & 0.766 & 0.766 & 0.766 & 0.766 & 1.002 & 0.641 \\
	 & 4   & 1.958 & 1.958 & 1.958 & 1.958 & 1.529 & 0.974 \\
	 & 8   & 4.002 & 4.002 & 4.002 & 4.002 & 1.638 & 1.031 \\
\bottomrule
\end{tabular}
\end{table}

\section{AI Disclosure}
The authors obtained the main result, with assistance from OpenAI's GPT Astra and ChatGPT Sol 6 in the initial algorithm design and in developing some of the lemmas. The manuscript was written primarily by the authors, with editorial assistance from Google's Gemini Neon.

\appendix
\section{Complexity of R\&R on Constant-Degree Graphs}\label{app:rr-complexity}

In this appendix, we analyze the complexity of the basic R\&R algorithm from Section~\ref{sec:rr} on directed graphs of constant maximum in-degree and out-degree.

\begin{lemma}\label{lem:work}
Assume constant maximum in-degree and out-degree. For any integer $1 \le k \le n$, settling each source from itself and running the first $k - 1$ iterations of \texttt{R\&R} from Section~\ref{sec:rr} takes $O(nk)$ time, excluding the initialization of $D$ and $\settled$. During this execution, each source modifies $O(k)$ entries of $D$ and $\settled$, and the auxiliary space outside $D$ and $\settled$ is $O(nk)$.
\end{lemma}

\begin{proof}
Across all sources, \texttt{Settle} is called $O(nk)$ times, and by constant out-degree each call updates $O(1)$ entries of $D$. Once $(D[s, v], v)$ is pushed onto $H[s]$ by \texttt{Offer}, it is never pushed again unless $D[s, v]$ changes; hence the stacks $H[s]$ receive $O(nk)$ pushes and pops in total.

In Initial Report, each iteration scans all $m = O(n)$ edges, and each $\ptr[e]$ advances at most $k$ times, so Initial Report takes $O(mk) = O(nk)$ time in total. Moreover, the total number of pushes onto $Q$ equals the number of pushes onto $H$, which is $O(nk)$; since vertices have constant in-degree, Additional Report also takes $O(nk)$ time in total.

Each source performs $O(k)$ distance-pair updates and settlements, modifying $O(k)$ entries in its rows of $D$ and $\settled$. Total insertions into $L$, $H$, and $Q$ are $O(nk)$, and all other data structures use $O(n + m) = O(n)$ space, giving $O(nk)$ auxiliary space.
\end{proof}

Setting $k = n$ in Lemma~\ref{lem:work}, \texttt{R\&R} runs in $O(n^2)$ time and space on constant-degree graphs, including matrix initialization and output. For any directed graph with no negative-weight cycle, Johnson's reweighting followed by degree reduction produces a non-negatively weighted constant-degree graph with $O(n + m)$ vertices (negative-weight cycles are detected during preprocessing), so on general graphs both the time and space complexities are $O((n + m)^2)$.

\end{document}